\documentclass{article}

\usepackage{PRIMEarxiv}

\usepackage[utf8]{inputenc} 
\usepackage[T1]{fontenc}    
\usepackage{hyperref}       
\usepackage{url}            
\usepackage{booktabs}       
\usepackage{amsfonts}       
\usepackage{nicefrac}       
\usepackage{microtype}      
\usepackage{lipsum}
\usepackage{subcaption} 
\usepackage{fancyhdr}       
\usepackage{graphicx}       
\graphicspath{{media/}}     

\title{Information capacity of bounded electromagnetic environments from
Maxwell's equations
}

\author{
  Jie Zhang \\
  R\&D Department, Ranplan Wireless Network Design Ltd., Cambridge, UK \\
  School of Information Science and Technology, Harbin Institute of Technology, Shenzhen, China \\
  \texttt{Jie.zhang@ranplanwireless.com} \\
   \And
  Yu Shao \\
  School of Communications and Information Engineering,\\ Chongqing University of Posts and Telecommunications, Chongqing, China. \\
  \texttt{shaoyu@cqupt.edu.cn} \\
   \AND
   Hui Song \\
  R\&D Department, Ranplan Wireless Network Design Ltd., Cambridge, UK. \\
  \texttt{Hui.Song@ranplanwireless.com} \\
   \And
  Jiliang Zhang \\
  Department of Electronic Science and Technology, Northeastern University, Shenyang, China. \\
  \texttt{zhangjiliang1@mail.neu.edu.cn} \\
}

\begin{document}
\maketitle

\begin{abstract}
Electromagnetic waves are the primary carriers of
information in modern wireless systems, with most communication
occurring in complex indoor environments. Although advances in coding,
antenna design and signal processing have enabled technologies to
approach the Shannon capacity for a given channel, the physical origin
of the channel itself has not been treated as a fundamental limit. Here
we show that the maximum achievable information capacity in a bounded
region is determined by the electromagnetic structure of the
environment. Starting from Maxwell's equations, we formulate propagation
as a linear operator defined by the Green's function of the Helmholtz
equation, whose singular spectrum reveals a finite set of spatial modes
acting as parallel communication channels. We introduce modal entropy as
a measure of spatial richness and derive a capacity bound determined by
the total propagation gain and the effective number of modes. This
framework unifies Shannon capacity, multiple-input multiple-output
systems and reconfigurable intelligent surfaces, demonstrating that
wireless capacity is an intrinsic physical property of space.
\end{abstract}


\section{Introduction}
Wave propagation in bounded environments is strongly influenced by
geometry, boundary conditions, and material properties. In
electromagnetics, the field inside a finite region is governed by
Maxwell's equations and therefore possesses a finite number of spatial
degrees of freedom (DoFs) at a given frequency. This fundamental
limitation appears in many areas of physics, including cavity
electrodynamics [\emph{1, 2}], wave chaos [\emph{3, 4}], and spectral
theory of the Helmholtz operator [\emph{5}], where the density of states
is determined by the volume and wavelength [\emph{6}]. However, the
implications of these physical constraints for information transmission
in complex environments remain incompletely understood.

Wireless communication systems operate entirely within such bounded
electromagnetic environments. Signals propagate through walls, floors,
and objects that scatter and absorb energy, producing multipath
interference and spatial diversity. Modern communication techniques such
as multiple-input multiple-output (MIMO) transmission [\emph{7, 8}]
exploit this diversity to increase data rates, but they do not change
the underlying electromagnetic structure of the environment. This raises
a fundamental question: what limits the amount of information that can
be transmitted through a given region of space?

While information theory [\emph{9, 10}] characterizes the capacity of a
specified communication channel, it does not explain how the channel
itself emerges from the underlying laws of electromagnetism, nor how the
physical structure of the environment determines the number of
independent communication modes available for information transfer. A
unified theoretical framework connecting Maxwell\textquotesingle s
equations [\emph{11, 12}], spectral theory [\emph{6, 13}] and
information theory [\emph{9, 10}] is therefore still missing.

Since the pioneering works of Maxwell [\emph{11}], Shannon [\emph{9}]
and Weyl [\emph{6}], electromagnetism, information theory and spectral
theory have developed largely independently [\emph{14}]. Here we
establish the missing link between these three foundations by
demonstrating that the information capacity of a bounded electromagnetic
environment is governed by the spectral properties of the Maxwell
propagation operator.

To establish this connection, we formulate electromagnetic propagation
in a bounded environment as a compact linear operator defined by the
dyadic Green\textquotesingle s function [\emph{15}] of
Maxwell\textquotesingle s equations. The compactness of the operator
guarantees a discrete singular-value decomposition, whose orthogonal
singular functions represent independent electromagnetic propagation
modes supported by the environment. The singular values quantify the
strength of these modes and provide a complete spectral description of
the environment that is independent of any particular antenna
configuration or communication protocol.

Based on this operator formulation, we introduce two global operator
invariants that characterize the information-carrying capability of an
electromagnetic environment. The first is the total propagation gain,
which measures the overall energy transfer supported by the environment.
The second is the modal entropy, which quantifies how uniformly
propagation energy is distributed among the available spatial modes.
Together, these quantities determine an intrinsic upper bound on the
achievable information capacity of the environment. This bound depends
only on the geometry, material properties and operating frequency of the
environment, rather than on specific transmitters, receivers or signal
processing techniques.

Using the spectral asymptotes of the Helmholtz operator [\emph{5}], we
further show that the number of independent propagation modes obeys
Weyl\textquotesingle s law [\emph{6}], increasing proportionally to the
physical volume and the cube of the wavenumber. This naturally leads to
the concept of information capacity density, expressed in bits per
second per hertz per cubic metre, which characterizes the intrinsic
information-carrying capability of space itself. The proposed framework
demonstrates that Shannon capacity and MIMO transmission can all be
understood as special manifestations of the same underlying modal
structure determined by Maxwell\textquotesingle s equations.

The resulting theory establishes a direct chain linking the physical
structure of an environment to its communication capability: geometry
and materials → Maxwell\textquotesingle s equations →
Green\textquotesingle s function → propagation operator → modal spectrum
→ operator invariants → information capacity.

By placing wireless communication within the broader framework of
operator theory, spectral physics and electromagnetics, this work shows
that the maximum information capacity of a bounded electromagnetic
environment is an intrinsic physical property of space. The framework
provides a first-principles foundation for understanding the fundamental
limits of wireless communications and offers a unified perspective that
connects electromagnetics, wave physics, information theory and
statistical physics.

\section{Results}
\label{sec:headings}

\subsection{Propagation operator of a bounded electromagnetic environment}
Electromagnetic propagation in a finite region is governed by Maxwell's
equations and therefore depends on the geometry, boundary conditions,
and material properties of the environment.

We consider time--harmonic electromagnetic fields in a bounded
three-dimensional region \(\Omega \subset \mathbb{R}^{3}\ \)representing
a physical environment such as a building interior. For angular
frequency \(\omega\), Maxwell's equations reduce to the vector Helmholtz
equation[\emph{16, 17}]
\begin{equation}
\nabla \times \nabla \times \mathbf{E}(\mathbf{r}) - k^{2}\varepsilon_{r}(\mathbf{r})\mathbf{E}(\mathbf{r}) = i\omega\mu_{0}\mathbf{J}(\mathbf{r})
\end{equation}
where \(k = \omega/c\)=\(2\pi/\lambda\) is the wavenumber,
\(\varepsilon_{r}(\mathbf{r})\) is the relative permittivity, and
\(\mathbf{J(r)\ }\)is the impressed current density. The solution can be
written in terms of the dyadic Green's function of the environment,
\begin{equation}
\mathbf{E}(\mathbf{r}) = \int_{\Omega}^{}{\mathbf{G}(\mathbf{r},}\mathbf{r}')\mathbf{J}(\mathbf{r}')d\mathbf{r}
\end{equation}
This representation defines a linear mapping between sources and fields.

We therefore introduce the propagation operator
\begin{equation}
(Hx)(\mathbf{r}) = \int_{\Omega}^{}{\mathbf{G}(\mathbf{r},}\mathbf{r}')x(\mathbf{r}')d\mathbf{r}'
\end{equation}
acting on square-integrable vector fields in the region \(\Omega\). For
bounded environments with finite loss, the Green's function is
square-integrable, and the operator \(H\) is compact [\emph{5}].
Compactness implies that propagation in any finite electromagnetic
environment can be expressed in terms of a discrete set of orthogonal
modes, independent of the particular transmitters or receivers used.
This operator formulation provides a natural description of the spatial
degrees of freedom (DoF) of the field [\emph{18-20}].

\subsection{Modal decomposition and spatial degrees of freedom}
By the singular-value decomposition of compact operators,
\begin{equation}
H = \sum_{m}^{}\sigma_{m}\mathbf{u}_{m}\mathbf{v}_{m}^{*}
\end{equation}
where \(\sigma_{m} \geq 0\) are singular values representing the
corresponding modal gains and \(\mathbf{u}_{m},\mathbf{v}_{m}\) are
orthonormal mode functions representing receiver-side and transmit-side
field patterns respectively, * representing conjugate transpose. If the
transmitter excites \(\mathbf{v}_{m}\), the environment produces the
corresponding received field \(\mathbf{u}_{m}\) scaled by
\(\sigma_{m}\).

These modes represent independent propagation channels supported by the
environment. Any excitation can be expanded as
\begin{equation}
\mathbf{x} = \sum_{m}^{}x_{m}\mathbf{v}_{m}
\end{equation}
and the received field becomes
\begin{equation}
y_{m} = \sigma_{m}x_{m}
\end{equation}

Thus, the environment behaves as a set of parallel spatial channels
whose strengths are determined solely by the operator spectrum. Because
the singular values decay to zero, only a finite number of modes
contribute significantly at a given frequency. This reflects the finite
spatial bandwidth of solutions of the Helmholtz equation in a bounded region.

\subsection{Modal entropy and total propagation gain}
The singular spectrum defines two global invariants of the environment.

The total propagation gain
\begin{equation}
G = \sum_{m}^{}\sigma_{m}^{2}
\end{equation}
measures the total field energy transferred through the environment.

The normalized modal power
\begin{equation}
p_{m} = \frac{\sigma_{m}^{2}}{\sum_{k}^{}\sigma_{k}^{2}}
\end{equation}
defines a probability distribution over modes.

We introduce the modal entropy
\begin{equation}
S = - \sum_{m}^{}p_{m}\log p_{m}
\end{equation}
and the effective number of modes
\begin{equation}
N_{eff} = e^{S}
\end{equation}

The propagation gain quantifies how efficiently energy is delivered,
while the modal entropy quantifies how uniformly the energy is
distributed among spatial modes. Environments with strong scattering
tend to have large entropy, whereas simple geometries concentrate power
in a few modes.

\subsection{Capacity bound from the operator spectrum}
When additive noise is present, each mode behaves as an independent
communication channel. For total transmit power \(P\), the achievable
information rate, i.e., the modal capacity, satisfies
\begin{equation}
C = B\sum_{m}^{}{\log}_{2}\left( 1+\frac{P_{m}\sigma_{m}^{2}}{N_{0}} \right)
\end{equation}
where \(\sum_{m}^{}{P_{m} = P}\). Using the concavity of the logarithm,
this expression can be bounded in terms of the operator invariants,
\begin{equation}
C \leq B{\log}_{2}\left( 1+\frac{P}{N_{0}}GN_{eff} \right)
\end{equation}

This bound depends only on the spectrum of the propagation operator and
not on antenna configuration, modulation scheme, or signal processing
algorithm. It therefore represents an intrinsic limit imposed by the
electromagnetic structure of the environment.

\subsection{Relation to Shannon and MIMO channel capacity}
The environment capacity bound naturally reduces to the classical
Shannon formula in the single-mode limit. If only one propagation mode
exists, then \(N_{eff} = 1\), and the bound becomes
\begin{equation}
C \leq B{\log}_{2}\left( 1+\frac{P}{N_{0}}G \right)
\end{equation}
which is identical to the Shannon capacity of a single-input
single-output channel.

For MIMO systems [\emph{21, 22}], the channel matrix admits a
singular-value decomposition whose singular values correspond to the
modal strengths of the environment operator restricted to the antenna
subspace. The MIMO capacity formula is therefore identical to the modal
capacity expression above, and the environment bound provides an upper
limit independent of the number of antennas. In particular, the rank of
the channel matrix cannot exceed the number of significant environment
modes, showing that the spatial DoFs exploited by MIMO are determined by
the propagation environment rather than by the array itself.

\subsection{Weyl scaling and information capacity density}
The number of spatial modes supported by a bounded region is determined
by the spectral properties of the Helmholtz operator. From Weyl's law
[\emph{6}], the number of eigenmodes below wavenumber \(k\ \)satisfies
\begin{equation}
N(k) = \frac{V}{6\pi^{2}}k^{3} + O(k^{2})
\end{equation}
where \(V\ \)is the physical volume of the environment.

Since the singular values of the propagation operator are associated
with these modes, the effective number of propagation channels obeys
\begin{equation}
N_{eff} \propto Vk^{3}
\end{equation}
Substituting this scaling into the capacity bound yields a universal
limit.

To obtain a quantity independent of the size of the environment, we
define the information capacity density
\begin{equation}
C_{\rho} = C/BV
\end{equation}
where \emph{C} is the total information capacity of the environment and
\emph{B} is the bandwidth in Hz. Using the mode bound,
\begin{equation}
C_{\rho}(f) \leq \frac{1}{V}\log_{2}\left( 1 + \frac{P}{N_{0}}G(f)cVk^{3} \right)
\end{equation}
where \(c = 1/6\pi^{2}\). This quantity has unit bits \(s^{-1}\) \(Hz^{-1}\) \(m^{-3}\) and
depends only on frequency, geometry, and materials. It characterizes the
intrinsic information capacity of space.

\subsection{Statistical environments and universal capacity law}
Real environments are not perfectly deterministic. Small changes in
geometry, frequency, or object placement modify the Green's function and
therefore the operator spectrum. The propagation operator can therefore
be treated as a random compact operator.

In strongly scattering environments, the singular spectrum approaches
that of random matrices, leading to an approximately uniform
distribution of modal power and
\begin{equation}
S \approx \log N
\end{equation}
In this regime the effective number of modes approaches the maximum
allowed by Weyl's law, and the capacity bound becomes universal,
\begin{equation}
\langle C\rangle \leq B{\log}_{2}\left( 1 + \frac{P}{N_{0}}\langle G\rangle e^{\langle S\rangle} \right)\
\end{equation}
where
\(\left\langle C \right\rangle,\ \ \left\langle G \right\rangle\ and\ \ \left\langle S \right\rangle\ \)denote
the expected value of the capacity, propagation gain and modal entropy
over different realizations of the electromagnetic environment,
respectively.

This behaviour is analogous to wave chaos in complex cavities, where the
field statistics are governed by random matrix theory [\emph{23, 24}].

\begin{figure}[t]
  \centering
\begin{subfigure}[b]{0.23\textwidth}
\centering
\includegraphics[width=\textwidth]{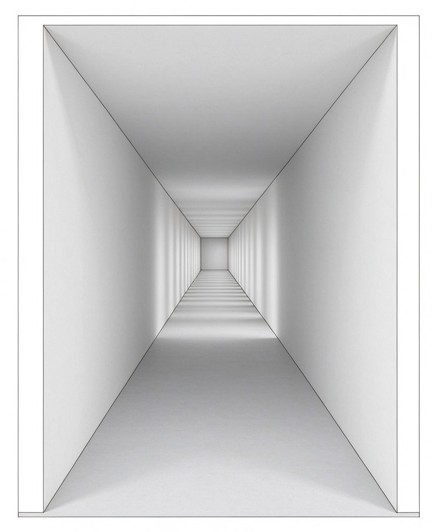}
\caption{}
\label{fig:a}
\end{subfigure}
\hfill
\begin{subfigure}[b]{0.32\textwidth}
\centering
\includegraphics[width=\textwidth]{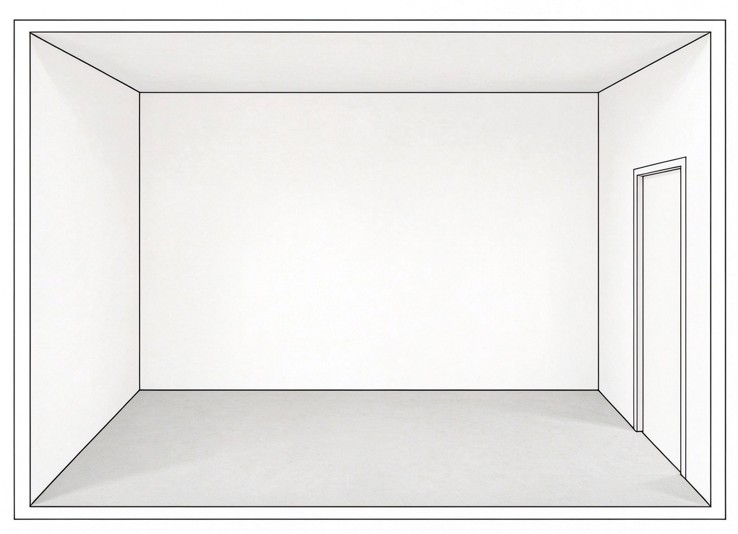}
\caption{}
\label{fig:b}
\end{subfigure}
\hfill
\begin{subfigure}[b]{0.43\textwidth}
\centering
\includegraphics[width=\textwidth]{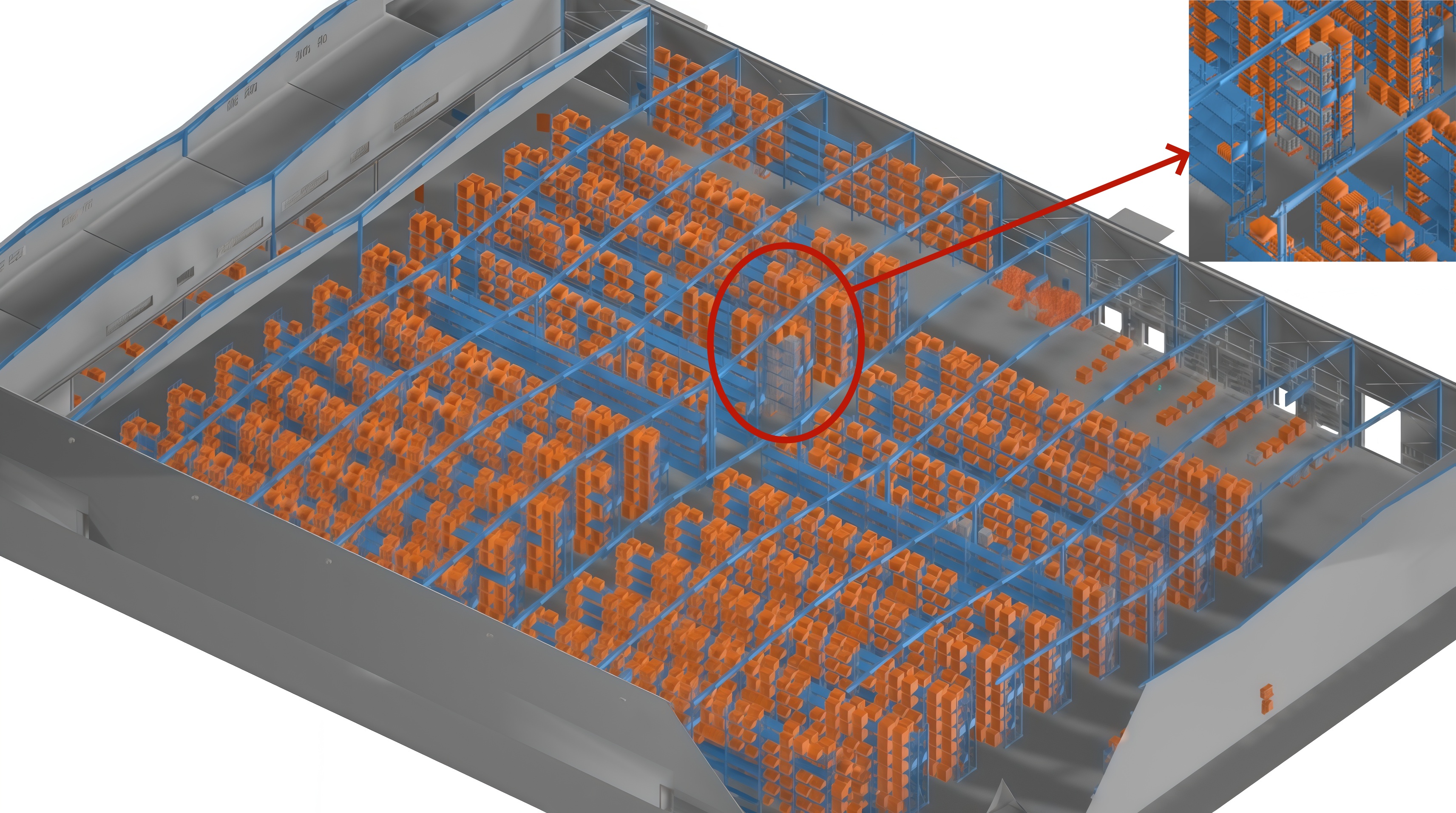}
\caption{}
\label{fig:c}
\end{subfigure}

\vspace{0.5em}
\begin{subfigure}[b]{0.33\textwidth}
\centering
\includegraphics[width=\textwidth]{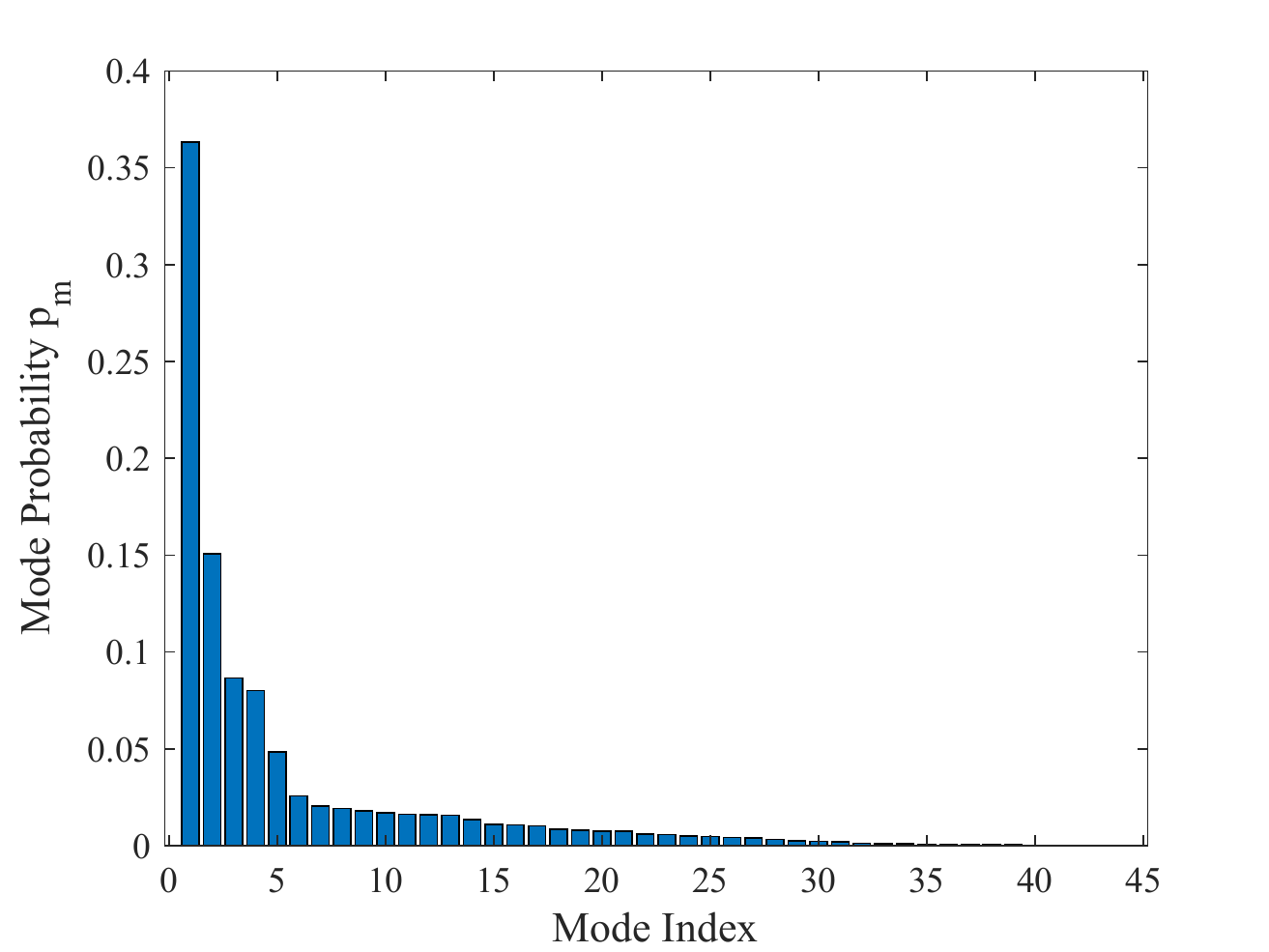}
\caption{}
\label{fig:d}
\end{subfigure}
\hfill
\begin{subfigure}[b]{0.33\textwidth}
\centering
\includegraphics[width=\textwidth]{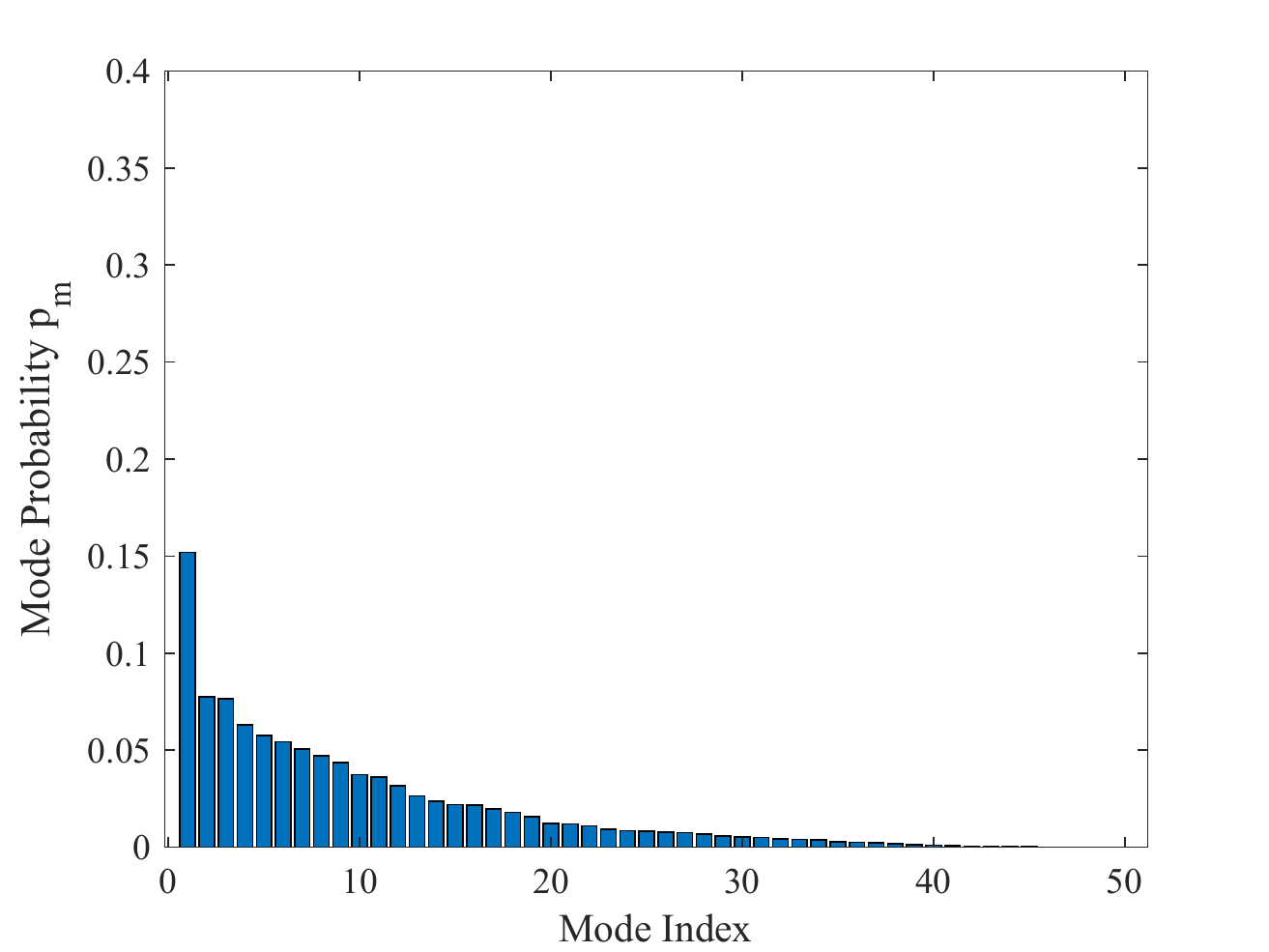}
\caption{}
\label{fig:e}
\end{subfigure}
\hfill
\begin{subfigure}[b]{0.33\textwidth}
\centering
\includegraphics[width=\textwidth]{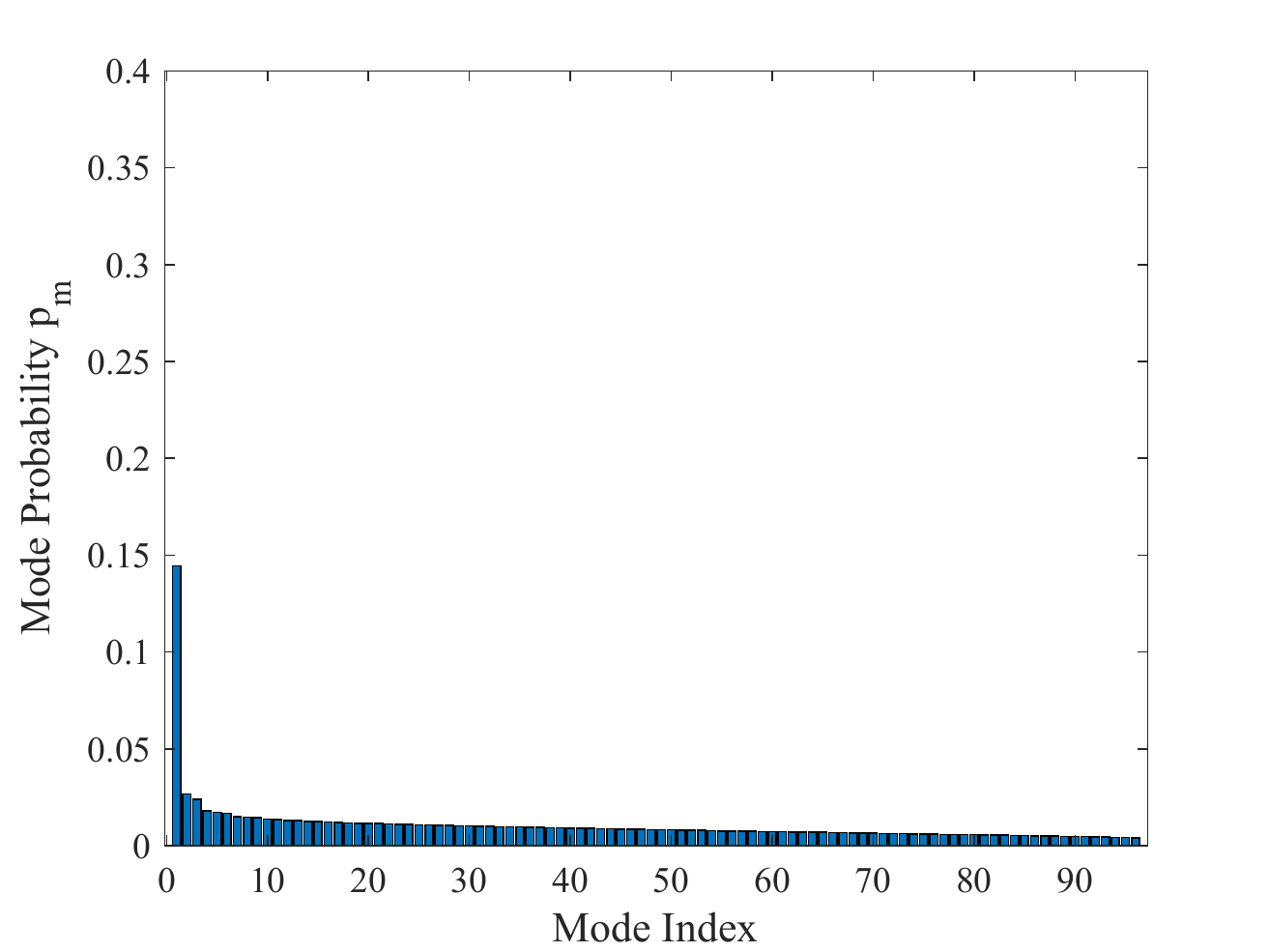}
\caption{}
\label{fig:f}
\end{subfigure}
  
\caption{Typical bounded environments and coresponding mode probability
distributions at 2.4 GHz. (a) Corridor. (b) Empty room. (c) Warehouse.
(d) Modal probability distribution in corridor. (e) Modal probability
distribution in empty room. (f) Modal probability distribution in
Warehouse.}
\label{fig:fig1}
\end{figure}

\subsection{Simulation verifications}
Ray tracing simulations are performed at 2.4 GHz in a corridor (Figure
1A), an empty room (Figure 1B) and a warehouse (Figure 1C), which
represent low, medium and high modal entropy environment, respectively.
The corresponding modal probability distributions are shown in Figure
1D-E respectively, and the modal entropy and effective number of modes
of the three bounded environments are shown in Table 1. It is seen that,
in simple environments such as corridor and empty room, the power is
concentrated in a few modes, leading to low entropy and limited
capacity; whereas in strongly scattering environments such as warehouse,
the power distributes more uniformly, and many independent modes and
higher capacity are supported. Because the number of modes is bounded by
the density of states of the Helmholtz operator, the information
capacity of space is fundamentally limited by the laws of
electromagnetism.

\begin{table}
 \caption{Table 1 Modal entropy and effective number of modes in typical bounded environments}
  \centering
  \begin{tabular}{@{}cccc@{}}
    \toprule
     Environment & Corridor & Empty room & Warehouse \\
    \midrule
    Modal entropy \emph{S}     & 3.49 & 4.55 & 6.12      \\
    Effective number of modes \(N_{eff}\)     & 32.8       & 94.6 & 454.9  \\
    \bottomrule
  \end{tabular}
  \label{tab:table}
\end{table}

\section{Discussion and outlook}
The results presented here show that the ability of a bounded region of
space to transmit information is fundamentally limited by its
electromagnetic modal structure. By formulating wave propagation as a
compact operator derived from Maxwell's equations, we demonstrate that
any finite environment supports only a finite number of independent
spatial field modes at a given frequency. The distribution of these
modes determines a modal entropy, while the total coupling strength
between transmit and receive modal subspaces defines the propagation
gain. Together these quantities impose an intrinsic upper bound on the
achievable information rate that depends only on the physical properties
of the environment.

This perspective differs from conventional communication theory, in
which the channel matrix is treated as a given object and system
performance is determined by signal processing, coding, or antenna
design. In the present formulation, the channel itself is generated by
the Green's function of the environment, and the number of independent
communication channels is limited by the spectral properties of the
Helmholtz operator. Antennas and algorithms can only excite the modes
that the environment already supports. Consequently, the ultimate
communication capability of a region of space is not determined solely
by the network, but by the electromagnetic structure of the environment
in which the network operates.

The modal description reveals a close analogy between wireless
propagation and other wave phenomena in bounded systems. The eigenvalue
spectrum of the Helmholtz operator determines the density of states of
the electromagnetic field, in the same way that the Laplacian spectrum
determines the modes of acoustic cavities or quantum particles in a box.
Weyl's law shows that the number of available modes grows proportionally
to the volume and to the cube of the wavenumber, which leads directly to
the scaling of the information capacity density derived here. This
connection places wireless propagation within the broader framework of
spectral theory and wave physics.

The introduction of modal entropy provides a natural measure of spatial
complexity. Environments with simple geometry or strong absorption
concentrate energy in a small number of modes and therefore have low
entropy, whereas strongly scattering environments distribute energy more
uniformly across many modes. This behaviour is analogous to the increase
of entropy in statistical mechanics as the number of accessible
microstates grows. In complex environments, the modal spectrum
approaches the statistics predicted by random matrix theory, consistent
with the theory of wave chaos in irregular cavities. In this regime the
effective number of modes approaches the maximum allowed by the density
of states, and the information capacity approaches the universal bound
determined by geometry and frequency.

The concept of information capacity density introduced here provides a
physical quantity that characterizes a region of space independently of
the communication system used. Expressed in units of bits per second per
hertz per cubic metre, this quantity depends only on frequency, material
properties, and geometry. It can therefore be regarded as an intrinsic
property of the environment, analogous to the density of states in
solid-state physics or the energy density of radiation in a cavity.
Because the modal spectrum can be obtained from channel measurements or
numerical simulations, the capacity density of real environments can be
evaluated experimentally.

These results have implications for the design of wireless systems and
built environments. Increasing transmit power or using larger antenna
arrays [\emph{25, 26}] cannot increase capacity beyond the limit imposed
by the available electromagnetic modes. Instead, the environment itself
must be considered as part of the communication system. Complex
geometries, scattering structures, and meta-surfaces [\emph{27, 28}] can
modify the modal distribution and increase entropy, but the total number
of modes remains bounded by the density of states of the Helmholtz
operator. This suggests that architectural design, material selection,
and electromagnetic engineering should be treated jointly when
optimizing future communication systems [\emph{29, 30}].

Although the present work was motivated by wireless communication, the
theory applies to any linear wave system in a bounded region. The same
operator formulation can be used for acoustic, optical, or elastic
waves, and the capacity bound derived here can be interpreted more
generally as a limit on the amount of information that can be carried by
any field governed by a wave equation. In this sense, the results
establish a link between electromagnetics, information theory, and
statistical physics, showing that the information capacity of space is
ultimately determined by the spectral properties of the underlying wave
operator.

Future work may extend this framework to time-varying environments,
nonlinear materials, and open systems where radiation to infinity must
be considered. Another open question is the relation between the modal
entropy introduced here and thermodynamic entropy in quantum and
classical field theories. Exploring these connections may provide
further insight into the fundamental limits of information transfer in
physical systems.

In summary, the modal theory developed here shows that a bounded
electromagnetic environment possesses a finite set of spatial field
states whose entropy and total coupling strength determine the maximum
achievable information capacity. This establishes wireless capacity as a
physical property of space governed by Maxwell's equations and provides
a unified framework for understanding wave propagation, spatial degrees
of freedom, and information transmission in complex environments.

\section{Acknowledgments}
This was was supported in part by European Commission grant 101072924 (JZ), and European Commission grant 101169044 (JZ)


\begin{thebibliography}{99}
\bibitem{1} S. Haroche, J. M. Raimond, \emph{Exploring the quantum: atoms, cavities and photons} (Oxford Univ. Press, 2006).
\bibitem{2} D. A. B. Miller, Z. Kuang, O. D. Miller, Tunnelling escape of waves. \emph{Nature Photonics}19, 284-290 (2025).
\bibitem{3} M. C. Gutzwiller, \emph{Chaos in classical and quantum mechanics} (Springer, 1990).
\bibitem{4} X. Zhang, Spectral statistics and wave-chaos transition in three-dimensional acoustic cavities. \emph{Chinese Physics B} 35, 060510 (2026).
\bibitem{5} M. Reed, B. Simon, \emph{Methods of modern mathematical physics I: functional analysis} (Academic Press, 1980).
\bibitem{6} H. Weyl, Über die asymptotische Verteilung der Eigenwerte. \emph{Nachr. Königl. Ges. Wiss. Göttingen} 110--117 (1911).
\bibitem{7} D. Tse, P. Viswanath, \emph{Fundamentals of wireless communication} (Cambridge Univ. Press, 2005).
\bibitem{8} G. J. Foschini, M. J. Gans, On limits of wireless communications in a fading environment when using multiple antennas. \emph{Wireless Pers. Commun.} 6, 311--335 (1998).
\bibitem{9} C. E. Shannon, A mathematical theory of communication. \emph{Bell Syst. Tech. J.} 27, 379--423, 623--656 (1948).
\bibitem{10}. R. G. Gallager, \emph{Information theory and reliable communication} (Wiley, 1968).
\bibitem{11} J. C. Maxwell, On physical lines of force. \emph{Philos. Mag.} 21, 161--175, 281--291, 338--348 (1861); 23, 12--24, 85--95 (1862).
\bibitem{12} J. C. Maxwell, \emph{A treatise on electricity and magnetism, vols. I--II} (Clarendon Press, Oxford, 1873).
\bibitem{13} G. Mårdby, J. Rowlett, A century of spectral geometry from Weyl to Milnor, Kac and beyond. \emph{Reviews in Mathematical Physics} 38, 2630001 (2026).
\bibitem{14} J. Zhu, Z. Wan, L. Dai. et al., Electromagnetic information theory: Fundamentals, modeling, applications, and open problems. \emph{IEEE Wireless Communications} 31, 156-162 (2024).
\bibitem{15} C. T. Tai, \emph{Dyadic green functions in electromagnetic theory} (IEEE Press, 1994) {[}2nd edn{]}.
\bibitem{16} H. Helmholtz, Über Integrale der hydrodynamischen Gleichungen, welche den Wirbelbewegungen entsprechen. \emph{J. Reine Angew. Math.} 55, 25--55 (1858).
\bibitem{16} J. D. Jackson, \emph{Classical electrodynamics} (Wiley, 1999) {[}3rd edn{]}.
\bibitem{17} O. M. Bucci, M. D. Migliore, Degrees of freedom and sampling representation of electromagnetic fields: concepts and applications. \emph{IEEE Antennas and Propagation Magazine} 67, 10-22 (2024).
\bibitem{19} M. Gustafsson, Degrees of freedom for radiating systems. \emph{IEEE Transactions on Antennas and Propagation} 73, 1028-1038(2025).
\bibitem{20} M. Gustafsson, Shadow area and degrees of freedom for free-space communication. \emph{IEEE Journal on Selected Areas in Information Theory} 6, 325-337 (2025).
\bibitem{21} I. E. Telatar, Capacity of multi-antenna Gaussian channels. \emph{Eur. Trans. Telecommun.} 10, 585--595 (1999).
\bibitem{22} A. Goldsmith, S. A. Jafar, N. Jindal, et al., Capacity limits of MIMO channels. \emph{IEEE Journal on selected areas in Communications} 21, 684-702 (2003).
\bibitem{23} M. L. Mehta, \emph{Random Matrices} (Elsevier, 2004) {[}3rd edn{]}.
\bibitem{24} R. Couillet, M. Debbah, \emph{Random matrix methods for wireless communications} (Cambridge Univ. Press, 2011).
\bibitem{25} A. S. Y. Poon, R. W. Brodersen, D. N. C. Tse, Degrees of freedom in multiple-antenna channels: A signal space approach. \emph{IEEE Transactions on Information Theory} 51, 523-536 (2005).
\bibitem{26} W. Li, T. Gong, C. Huang, et al., Electromagnetic information theory for holographic MIMO communications. \emph{IEEE Communications Surveys \& Tutorials} 28, 6211-6240 (2026).
\bibitem{27} C. J. Davenport, J. M. Rigelsford, J. Zhang, et al., "Periodic comb reflection frequency selective surface for interference reduction" in \emph{proceedings of the 2013 Loughborough Antennas \& Propagation Conference} (IEEE, 2013), pp. 615-618.
\bibitem{28} Z. Li, H. Hu, J. Zhang, et al., Coverage analysis of multiple transmissive RIS-aided outdoor-to-indoor mmWave networks. \emph{IEEE Transactions on Broadcasting} 68, 935-942 (2022).
\bibitem{29} J. Zhang, A. A. Glazunov, W. Yang, et al., Fundamental wireless performance of a building. \emph{IEEE Wireless Communications} 29, 186-193 (2022).
\bibitem{30} J. Zhang, A. A. Glazunov, J. Zhang, Wireless performance evaluation of building layouts: Closed-form computation of figures of merit. \emph{IEEE Transactions on Communications} 69, 4890-4906 (2021).
\end{thebibliography}

\end{document}